\documentclass[9pt,twocolumn]{article}
\usepackage[
  paperwidth=223mm,
  paperheight=279mm,
  left=20mm,
  right=20mm,
  top=16mm,
  bottom=16mm,
  columnsep=5mm
]{geometry}
\usepackage{newtxtext,newtxmath}

\usepackage{graphicx}

\renewenvironment{abstract}
	{\begin{center}\begin{minipage}{0.86\textwidth}}
	{\end{minipage}\end{center}\vspace{0.5\baselineskip}}

\date{}

\renewcommand\refname{References and Notes}

\makeatletter
\renewcommand{\fnum@figure}{\textbf{Fig.~\thefigure.}}
\renewcommand{\fnum@table}{\textbf{Table \thetable.}}
\long\def\@makecaption#1#2{%
  \vskip\abovecaptionskip
  \sbox\@tempboxa{\small #1\ #2}%
  \ifdim \wd\@tempboxa >\hsize
    {\small #1\ #2\par}
  \else
    \global \@minipagefalse
    \hb@xt@\hsize{\hfil\box\@tempboxa\hfil}%
  \fi
  \vskip\belowcaptionskip}
\makeatother

\usepackage{scicite}

\usepackage{url}
\usepackage[colorlinks=true,citecolor={blue!60!black},linkcolor={blue!60!black},urlcolor={blue!60!black}]{hyperref}
\makeatletter
\renewcommand\@biblabel[1]{\hypertarget{citenum.#1}{}#1.}
\renewcommand\citeform[1]{\hyperlink{citenum.#1}{#1}}
\makeatother

\def\scititle{
	Heat transfer between two individual molecules
}
\title{\bfseries \boldmath \scititle}

\author{
	Mohammad~Musavinezhad$^{1,2}$,
	Vahid~Sandoghdar$^{1,2\ast}$,
	Alexey~Shkarin$^{1\ast}$\and
	\small$^{1}$Max Planck Institute for the Science of Light, Erlangen, Germany. \and\
	\small$^{2}$Department of Physics, Friedrich Alexander University Erlangen-Nuremberg, Erlangen, Germany.\and\
	\small$^\ast$Corresponding authors. Email: vahid.sandoghdar@mpl.mpg.de;  alexey.shkarin@mpl.mpg.de
}

\makeatletter
\renewcommand\subsubsection{\@startsection{subsubsection}{3}{\z@}{1.5ex plus .3ex minus .2ex}{0.5ex}{\normalfont\normalsize\bfseries}}
\makeatother
\begin{document}

\twocolumn[
\begin{@twocolumnfalse}
\maketitle
\begin{abstract} \small
Thermal phenomena are commonly treated as macroscopic processes that obey the laws of statistical physics. At the microscopic level, however, heat generation and transfer must involve individual atoms and molecules. In this work, we exploit the dispersive coupling between a single dibenzoterrylene (DBT) molecule and its nearby two-level systems (TLS) in an anthracene microcrystal to realize a molecular temperature sensor with millikelvin sensitivity at liquid-helium temperatures. Furthermore, we investigate femtowatt-scale heat generation from individual DBT molecules and attowatt-scale heat transfer to the sensor molecule located at sub-micrometer separations, revealing the non-equilibrium character of heat propagation from a quantum emitter. Our experimental platform provides a gateway for exploring fundamental thermal phenomena at the nanometer scale and quantum level.
\end{abstract}
\end{@twocolumnfalse}
]

\noindent
Conductive heat transfer in dielectrics and semiconductors relies on microscopic mechanical interactions between their constituent atoms and molecules. Although modern solid-state physics describes heat in terms of individual quanta of vibrational modes, phonons~\cite{Ashcroft1976, Chen2005}, laboratory experiments are typically only sensitive to ensemble-averaged effects generated by macroscopic sources. Furthermore, such studies rely on the measurement of temperature, a quantity that is strictly defined at thermodynamic equilibrium. The desire to understand these processes at the molecular and quantum levels motivates the development of new approaches and measurement tools.

A variety of nanoscale thermometry techniques have been demonstrated in recent years, including quantum-emitter-based sensing~\cite{Chen2023,Esteso2023}, scanning thermal microscopy~\cite{Gomes2015,Menges2016,Fonck2025}, thermometry with SQUID-on-tip~\cite{Halbertal2016,Halbertal2017,Rog2026} or electron energy loss spectroscopy~\cite{Mecklenburg2015,Liu2025}, but these have been limited in their sensitivity, spatial resolution and ease of access. In this study, we show how single molecules embedded in a crystal can be used for spatially-resolved detection of ultraweak heating powers. More importantly, we present measurements of heat transfer between two individual molecules and set the stage for investigating non-equilibrium heat propagation with nanometer precision. Beside its importance for fundamental physics, understanding these effects is key for modeling and improving thermalization in nanoscale electronic and optical devices~\cite{Pop2010,Philips2022,Meenehan2015,Riedinger2016,Ren2020,Mayor2025}.

\begin{figure*}
\centering
\includegraphics[width=\textwidth]{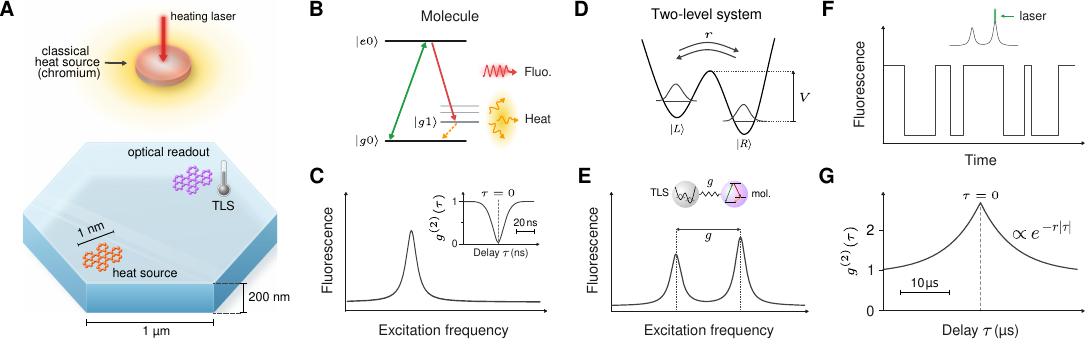}
\caption{\textbf{Experimental system and measurements.} (\textbf{A}) A two-level system (TLS) coupled to a nearby molecule acts as a nanoscopic thermometer inside a nanoprinted AC crystal with micron-sized lateral dimensions and an axial thickness of about 200\,nm. Local heat can be generated either through laser illumination of a nearby chromium microstructure or by other ``heater'' molecules in the AC crystal. (\textbf{B}) Energy level diagram of the molecular emitter showing resonant optical excitation on the zero-phonon line (green arrow), fluorescence emission (red solid arrow), and subsequent nonradiative decay associated with generation of heat (orange dashed arrow). (\textbf{C}) Fluorescence excitation spectrum of a single molecule. The $g^{(2)}(\tau)$ measurement in the inset illustrates an antibunching effect at nanosecond time scales. (\textbf{D}) Schematic representation of a double-well potential for a TLS that undergoes transitions at rate $r$. (\textbf{E}) Splitting of the molecular resonance due to dispersive coupling to a TLS. (\textbf{F}) Fluorescence intensity jumps originating from TLS transitions. Inset represents cases of laser excitation on molecular resonance (bright) and off molecular resonance (dark). (\textbf{G}) Intensity autocorrelation function $g^{(2)}(\tau)$ shows bunching at microsecond time scales.}
\label{fig:overview}
\end{figure*}

Figure~\ref{fig:overview}A illustrates the central elements of our experimental platform. We used noncontact electrohydrodynamic nanoprinting~\cite{Hail2019,Musavinezhad2024} to produce an anthracene (AC) crystal of micrometer lateral extension and a height of about 200\,nm, lightly doped with dibenzoterrylene (DBT) molecules. The microcrystal was printed on a glass substrate in close proximity to a chromium micro-structure (Fig.~\ref{fig:overview}A). Upon laser illumination, the latter absorbs about 50\% of the incident power and converts it to heat, thus serving as a local micro-oven. Absorption by the AC crystal and its underlying silica substrate is negligible in our wavelength regime.

\vspace{-10pt}
\section*{TLS-molecule coupling}
The guest-host system DBT:AC enjoys widespread use in quantum optics and nanoscale sensing because it exhibits strong and stable lifetime-limited optical transitions in the region of 780\,nm at cryogenic temperatures~\cite{Nicolet2007,Toninelli2021}. In well-ordered host crystals, scanning the frequency of a continuous-wave laser across the molecular resonance and detecting the red-shifted fluorescence yields a spectrally stable Lorentzian profile (Fig.~\ref{fig:overview}B, C) with a linewidth of approximately 40\,MHz. In disordered matrices such as polymers, however, these lines undergo pronounced spectral diffusion, leading to broadening by one to two orders of magnitude. The origin of this behavior is attributed to the presence of two-level systems (TLSs), which describe structural instabilities in amorphous or defective crystalline hosts~\cite{Phillips1972,Anderson1972}. In a phenomenological picture, fluctuations between the two states of the surrounding TLSs modulate the resonance frequency of a guest molecule in a stochastic fashion~\cite{Moerner1994, Osadko2003,Reitz2020}.

In high-quality crystals, TLSs are so rare that guest molecules are either unperturbed or are affected by very few of them in their vicinity~\cite{Basche1992,Segura2001,Bauer2003,Gerhardt2009,Zumbusch1993}. In the case of coupling to only one TLS, jumps between its two distinct structural configurations caused by quantum tunneling or thermally activated barrier hopping (Fig.~\ref{fig:overview}D) can give rise to a well-resolved doublet in the molecular resonance (Fig.~\ref{fig:overview}E). We found that nanoprinting of AC crystals can result in up to 50\% of the DBT molecules to be coupled to TLSs. For thermally-activated transitions, TLS state changes follow the characteristic Arrhenius temperature dependence with a switching rate $r(T)\propto e^{-V/k_\mathrm{B}T}$, where $V$ represents the TLS barrier height, $k_\mathrm{B}$ is the Boltzmann constant, and $T$ denotes the temperature. Thus, while TLSs are usually considered to be a nuisance, their exponential temperature dependence allows for determining the local temperature with sub-millikelvin precision.

\begin{figure*}[t]
\centering
\includegraphics{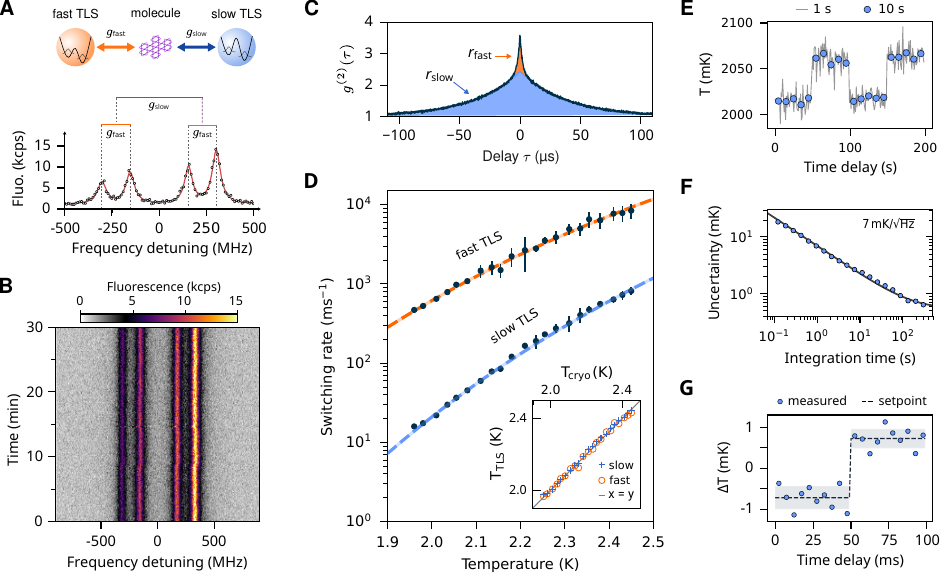}
\caption{\textbf{TLS-based nanothermometry} (\textbf{A}) An excitation scan of the readout molecule. The resonance is split into four peaks through interaction with two TLSs with different switching rates, see inset. (\textbf{B}) Repeated scan of the molecular resonances over 30 minutes. (\textbf{C}) Intensity autocorrelation function of the molecular fluorescence when the excitation frequency was tuned to the strongest resonance (see (A)). The characteristic switching times are 40\,\textmu s and 2\,\textmu s for the slow (blue) and fast (orange) TLS, respectively. (\textbf{D}) Dependence of the switching rates on sample temperature. Error bars show one standard deviation. Inset plots the temperature deduced from the TLSs against the cryostat temperature. (\textbf{E}) Temperature of the sample as the laser power illuminating the chromium microstructure was modulated in a periodic fashion. Gray and blue symbols represent the temperature extracted from the autocorrelation data similar to (C) with 1\,s or 10\,s integration time, respectively. (\textbf{F}) Standard deviation of the measured temperature as a function of the integration time. The line is a fit to $\sigma_{\rm T}=\sqrt{a^2/t+\sigma_0^2}$ with $a=7$\,mK/$\sqrt{\text{Hz}}$. (\textbf{G}) Similar to (E), but for faster modulation of the heating laser. Each data point was effectively integrated by about 1000\,s. Shaded areas show $\pm1\sigma$ of the measured values with $\sigma \approx300$\,\textmu K.}
\label{fig:TLS_detection}
\end{figure*}

\section*{TLS-based nanothermometry}
When the frequency of the excitation laser is tuned to one of the doublet resonance peaks of a TLS-coupled molecule, jumps between the TLS states cause intermittency in the molecular fluorescence signal (Fig.~\ref{fig:overview}F). As illustrated in Fig.~\ref{fig:overview}G, such a stochastic telegraph signal with switching rate $r$ leads to a photon bunching effect observed in the second-order intensity autocorrelation function $g^{(2)}(\tau)$~\cite{Zumbusch1993}.

In what follows, we will work with a molecule that was simultaneously coupled to two TLSs, resulting in two pairs of peaks as the excitation laser frequency was scanned (Fig.~\ref{fig:TLS_detection}A). Hereafter, we refer to this molecule as the ``readout molecule." Repeated scans in Fig.~\ref{fig:TLS_detection}B show that the spectrum was extremely stable, enabling experiments that required continuous resonant excitation over several hours. As presented in Fig.~\ref{fig:TLS_detection}C, the intensity autocorrelation function revealed a bi-exponential decay, governed by the switching dynamics of the two individual TLSs. We note that Fig.~\ref{fig:TLS_detection}C omits data recorded at short delays below 40\,ns, where the photon statistics shows antibunching (see inset in Fig.~\ref{fig:overview}C). We verified that as $\tau$ approached zero, $g^{(2)}(\tau)$ dipped below 0.5, confirming that the detected signal originated from a single quantum emitter.

The symbols in Fig.~\ref{fig:TLS_detection}D display the temperature dependence of the switching rates for both TLSs as the cryostat temperature was varied between 1.95\,K and 2.45\,K. The switching dynamics can be well described by an Arrhenius activation law (curves in Fig.~\ref{fig:TLS_detection}D), spanning nearly two orders of magnitude in rate. We deduce barrier heights of $V/k_\mathrm{B}= 30$\,K and 40\,K from the fits for the faster and slower TLSs, respectively. With a relative temperature sensitivity of $\frac{1}{r}\frac{\mathrm{d}r}{\mathrm{d}T}\approx0.8$\,\%/mK in the case of the slower TLS, we reach mK temperature resolution for integration times of seconds. This surpasses previously reported values for single-emitter-based nanothermometry by more than an order of magnitude~\cite{Chen2023,Esteso2023}. The typical power absorbed by the TLS can be estimated as $P_\mathrm{TLS}\approx V\times r$, which amounts to about 10\,aW at 2\,K.

To assess the thermometer performance further, we increased the local temperature by shining a separate laser on the chromium microstructure (Fig.~\ref{fig:overview}A). We simultaneously extracted the temperature from the transition rate of the slow TLS, using the Arrhenius law (inset in Fig.~\ref{fig:TLS_detection}D). Figure~\ref{fig:TLS_detection}E reveals temperature modulations of about 45\,mK as the heating laser beam (power $\sim$400\,nW) was chopped at a period of 100\,s. The readout molecule was excited at a very low power of 80\,pW. The measurement accuracy in these experiments is ultimately expected to be limited by the stability of the cryostat temperature. Thus, to minimize thermal perturbations, we turned off the liquid helium level meters in the cryostat and investigated the readout accuracy as a function of the integration time. Analysis of these data in Fig.~\ref{fig:TLS_detection}F indicates a measurement noise of about 7\,mK/$\sqrt{\text{Hz}}$.

While high-resolution measurements of the absolute temperature are constrained by residual fluctuations of the cryostat base temperature, changes can be determined more accurately using synchronized measurements. To demonstrate this capability, we modulated a heating laser power of about 10\,nW with a period of 100\,ms. As shown in Fig.~\ref{fig:TLS_detection}G, a small change of $\Delta T = 1.4$\,mK could clearly be resolved with a high temporal resolution of 5\,ms.
\vspace{-25pt}

\section*{A single molecule as a heat source}

While an idealized atom emits a photon after every excitation event, realistic solid-state emitters have a lower quantum efficiency. In particular, a portion of the excitation energy is transferred to mechanical energy, which is eventually converted to heat. In molecules, this thermal dissipation primarily stems from nonradiative decay and vibrational relaxation. The corresponding intra-molecular vibrational quanta roughly span frequencies between 5\,THz and 100\,THz, equivalent to characteristic temperatures of 240\,K to 4800\,K~\cite{Gurlek2025}. Rapid vibrational cooling of the molecule on a picosecond timescale subsequently generates pulses of phonons~\cite{Hill1988}. The upper limit on the frequency of these phonons is roughly set by the size of the guest molecule and the crystal lattice constant, reaching values up to several THz~\cite{Clear2020}, which is at least an order of magnitude higher than that of conventional thermal phonons. For DBT:AC, we expect between 6\,\% and 34\,\% of the absorbed optical power to be converted to heat, with the spread stemming from the uncertainty in our knowledge of the quantum efficiency~\cite{Musavinezhad2023}. It, thus, follows that a single DBT molecule can serve as a point-like source of heat.

To investigate heat generation and transport from a single-molecule source, we identified various DBT molecules in the AC microcrystal. We refer to such molecules as ``heater molecules.'' Exploiting the narrow resonances of DBT at cryogenic temperatures, we used an independent secondary laser to selectively excite a heater molecule at its resonance frequency, typically detuned by several hundred GHz from that of the readout molecule. In order to distinguish the broadband fluorescence of the heater molecule from that of the readout molecule, we used interleaved pulse excitation with a period of 2\,\textmu s, so that only the heater or the readout molecule was excited at any given moment. The modulation period was set much shorter than the TLS characteristic transition time of 40\,\textmu s to prevent multiple transitions within an excitation window.

\begin{figure}[t]
\centering
\includegraphics{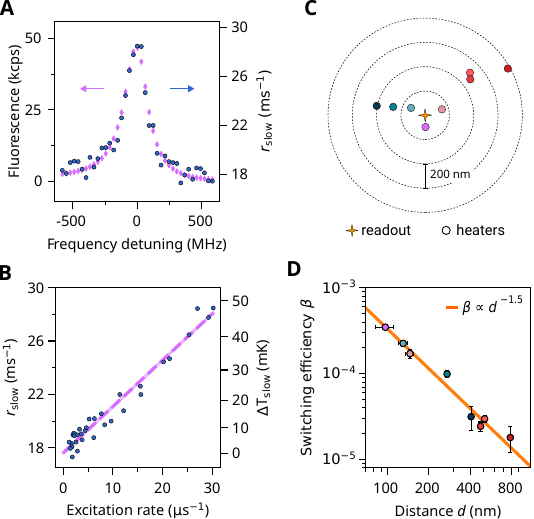}
\caption{\textbf{A single molecule as a heat source.} (\textbf{A}) Fluorescence signal (magenta diamonds, left axis) of a heater molecule located 100\,nm away from the readout molecule and the slow TLS switching rate (blue dots, right axis) as a function of the laser frequency detuning with respect to the resonance of the heater molecule. (\textbf{B}) Dependence of the TLS switching rate (left axis) and the temperature rise deduced from it (right axis) on the excitation rate of the heater molecule. The slope of the fitted line yields the TLS switching efficiency $\beta$ of this heater molecule. Note that the right-hand vertical axis does not follow a linear scale. (\textbf{C}) Location of the eight examined heater molecules with respect to the readout molecule (marked as a star). (\textbf{D}) Dependence of the TLS switching efficiency on the distance between the heater and the readout molecules. The orange line is a fit to a power law $\beta\propto d^n$ with $n=-1.5\pm0.1$.}
\label{fig:molecule_heater}
\end{figure}

Given that a single molecule can emit energy only upon excitation, we expect the power of its thermal emission to be proportional to the population of its excited state and, thus, the fluorescence signal. Figure~\ref{fig:molecule_heater}A confirms that the fluorescence signal, resulting from scanning the laser frequency across the resonance of the heater molecule (magenta diamonds, left axis) correlates with changes in the switching rate $r_{\rm slow}$ of the slow TLS (blue circles, right axis). We now define the TLS switching efficiency, denoted by $\beta$ and determined by relating the excitation rate of the heater molecule to $r$. The slope of the data in Fig.~\ref{fig:molecule_heater}B yields $\beta\approx3.5\times 10^{-4}$, indicating that about one in every 3000 excitation cycles of the heater molecule leads to a transition in the slow TLS. The measurements were performed at very low excitation powers.
The data in Fig.~\ref{fig:molecule_heater}A,B let us estimate a generated heat of 3\,pW from a heater molecule at saturation, out of which a power of $P_\mathrm{TLS}=V\times r^{\rm mol}\approx\mathrm{5\,aW}$ (i.e., part per million) is absorbed by the TLS. Here, $r^{\rm mol}$ denotes the switching rate caused by the heater molecule. In arriving at this estimate, we considered the upper limit for the nonradiative decay of DBT within the range of its expected quantum efficiency. The noise floor in Fig.~\ref{fig:molecule_heater}A corresponds to a heating power of about 150\,fW and an absorbed power of $P_\mathrm{TLS}\approx0.2$\,aW.

The exquisite spectral selectivity in the DBT:AC system also allowed us to localize the positions of different DBT molecules within the crystal, one by one, with about 10\,nm precision. Figure~\ref{fig:molecule_heater}C depicts the locations of eight heater molecules at distances 100\,nm $< d < 800$\,nm from the readout molecule, which is marked by a star. As displayed in Fig.~\ref{fig:molecule_heater}D, we found that $\beta$ decreases by more than an order of magnitude as $d$ increases, following a trend that is well described by an empirical power law $\beta\propto d^{n}$, where $n=-1.5\pm 0.1$. To our knowledge, these results represent the first direct mapping of the nanoscale heat propagation from a point-like heat source.

Several effects could be responsible for the observed scaling behavior, including the nature of phonon propagation (ballistic versus diffusive regimes) and the roles of geometry and dimensionality. Fourier law for diffusive heat conduction in three-dimensional (3D) space would imply $n=-1$ because $\beta$ scales with the local density of phonons, which in turn scales proportionally with temperature change over small temperature intervals. In ballistic transport, on the other hand, the density of the freely propagating phonons would follow $n=-2$ and $n=-1$ for 3D and 2D geometries, respectively \cite{Chen1996}. Considering that the thickness of the AC crystal (about 200\,nm) is less than the lateral spread of the measurement field~\cite{Benderskii1974}, the effective dimensionality of our system can fall between 2D and 3D. Furthermore, it is possible that the mean free path of the non-equilibrium high-energy phonons generated by a molecule is effectively shortened due to scattering by crystal boundaries, defects, and other phonons. This would place heat transport in a crossover regime between purely ballistic and fully diffusive propagation. Finally, we point out that the difference in the axial positions of the DBT molecules was not taken into account in our localization microscopy analysis.
\vspace{-10pt}
\section*{Non-equilibrium pulse of phonons}
For conventional sources of thermal energy, heat propagation at liquid helium temperature takes place via low-frequency acoustic phonons (100s of GHz) with a mean free path reaching tens of micrometers in an AC crystal~\cite{Benderskii1974}. An optically-excited molecule, however, also generates non-equilibrium high-energy phonons, which are expected to dissipate within a few picoseconds in AC at cryogenic temperatures~\cite{Hill1988}. While the phonon velocity comprises a certain degree of dispersion, a mean group velocity of 2\,km/s~\cite{Dye1989,Kamencek2022} would indicate a characteristic decay length in the order of 20\,nm. Therefore, to ensure direct access to non-equilibrium phonons, it would be desirable to minimize the distance between the TLS sensor and the heater molecule. We chose the readout molecule itself as the heat source and examined its effect on the two TLSs that were coupled to it.

\begin{figure}[t]
\centering
\includegraphics{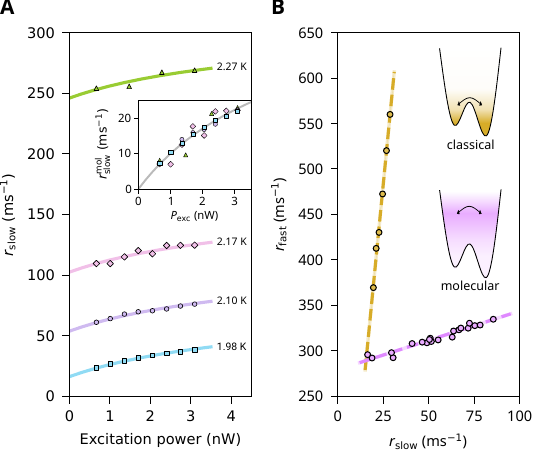}
\caption{\textbf{Non-equilibrium heat generation by single molecules} (\textbf{A}) Change in the slow TLS transition rate induced by heating the readout molecule, measured at four different cryostat base temperatures noted in the figure. Inset shows the contribution from the molecule obtained by subtracting the thermal rates from each data set. (\textbf{B}) Dependence of the transition rates of the two TLSs when the readout molecule was used as a heater (magenta symbols) and when heat was generated by the chromium microstructure under laser illumination (brown symbols). Applied laser powers ranged from 1\,nW to 15\,nW for molecular heating, and 20\,nW to 800\,nW for micro-oven heating. The dashed lines are linear fits with slopes of 0.65 and 20 for the molecular and classical heaters, respectively.}
\label{fig:non-equilibrium}
\end{figure}

In the measurements described earlier in this article, the laser power for monitoring the readout molecule was kept to a very low value in the range of 100 pW in order to avoid any spurious influence on the TLS sensors. To investigate the heating effect of that molecule, we recorded the switching rate of the slow TLS as a function of the laser power at four cryostat base temperatures. The symbols in Fig.~\ref{fig:non-equilibrium}A present the experimental data, and the curves display fits to them based on the conventional consideration of optical saturation. The consistently good fits in all measurements demonstrate that the TLS switching rate follows the trend of the excited-state population. The inset in Fig.~\ref{fig:non-equilibrium}A shows that the recorded molecule-induced switching rates ($r^{\rm mol}$) overlap, highlighting that the molecular heating effect is independent of the cryostat base temperature.

The magenta symbols in Fig.~\ref{fig:non-equilibrium}B present the switching rates of the slow and fast TLSs as the readout molecule was excited at laser powers between 1\,nW and 15\,nW. We find that the switching rates of the fast and slow TLSs caused by the heater molecule are proportional at a ratio $\Delta r_{\rm fast}/\Delta r_{\rm slow}=0.65$. This is in strong contrast to the much larger slope between $r_{\rm slow}$ and $r_{\rm fast}$ (brown symbols) when the sample was conventionally heated by the chromium microstructure under different laser powers. The discrepancy can be understood as follows. Conventional heating processes, which maintain thermal equilibrium, involve low-energy acoustic phonons that activate TLS transitions over the barrier. Since the barrier heights of the two TLSs in our work are larger than these phonon energies, the exponential trend of the Arrhenius law results in a much larger switching rate for the TLS with the lower barrier. In the case of a molecular heater, however, the TLS barrier heights are much lower than  the energies of the generated phonons. Consequently, switching rates become comparable for the two TLSs.
\vspace{-10pt}
\section*{Discussion and Outlook}
Traditional treatments of thermal conductivity invoke Fourier's law which states that the heat flux is proportional to the local temperature gradient, which in its very formulation relies on the macroscopic concept of thermal equilibrium~\cite{Ashcroft1976,Chen2005}. However, advances in modern science have prompted researchers to examine less conventional circumstances and regimes, such as ballistic and quasi-ballistic heat propagation, size-dependent heat conductivity, coherent thermal transport, second sound, and phonon focusing~\cite{Chen2021,Chen1996,Gu2018,Zhang2019,Fonck2025,Hartmann2006,Li2026}. When contextualizing these developments, it is helpful to draw analogy with the progress of optics and photonics in the 20th century, where starting with incandescent lamps, physicists developed the concept of coherence in light fields, invented the laser, exploited interference and diffraction to manipulate light, and succeeded in handling single molecules and generating single photons in the laboratory. Phononic studies are destined to follow the same path and would similarly benefit from the mastery of heat generation and propagation at the molecular and single-phonon level. The work reported in this article provides a decisive leap toward this goal.

We demonstrated a highly-sensitive nano-scale temperature sensor based on the intrinsically strong opto-mechanical coupling of molecules to TLSs in organic crystals and by exploiting the exponential temperature dependence of TLS transition rates. Furthermore, we showed that single molecules can be used as point-like sources of thermal energy, and notably, we provided evidence for accessing non-equilibrium high-energy pulses of phonons. Finally, we have shown that the exquisite spectral selectivity of molecular resonances in organic crystals allows one to map the locations of the individual source and readout molecules with nanometer spatial resolution. These results introduce important elementary building blocks for more sophisticated investigations of thermal processes at the molecular and nanoscopic level.

Examples of future explorations include the dependence on the geometric shape and size of the host crystal, extension of studies to mK temperatures, and design of localized heat sources based on microscopic and nanoscopic arrangements of molecules. A particularly exciting prospect is to exploit the well-defined transitions in molecules for generating pulses of phonons with ultrahigh temporal and spatial precision. To achieve that, one could excite a molecule with a pulsed laser via an excited-state vibronic transition and use the photons detected at the zero-phonon-line frequency for heralding. Furthermore, the discrete nature of TLS transitions can serve as a quantum mechanical platform for storing energy and as memory~\cite{Neeley2008}, which can be accessed and activated by phonon pulses. We note that in this respect, thermometry via TLS-coupled molecules is different from other recent demonstrations of thermal sensors, which exploit a macroscopic number of degrees of freedom based on phenomena such as photothermal effect~\cite{Gaiduk2010,Adhikari2020,Heylman2016,Hao2024}, thermal expansions~\cite{Chien2018,West2023}, or phonon-induced emitter dephasing~\cite{Chen2023,Esteso2023}. Optical characterization of TLSs via their coupling to quantum emitters can also serve as a powerful tool for understanding TLSs and their interaction mechanisms~\cite{Leggett2013,Muller2019, Li2024}. Aside from interests in fundamental processes, sensitive thermometry at low temperatures can also find applications in other areas of science and technology, e.g., for local monitoring of temperature in various platforms such as two-dimensional materials and quantum processors~\cite{Halbertal2017,Philips2022}.

\small
\setlength{\parindent}{0pt}
\subsubsection*{Acknowledgments}
We are grateful to Jan Renger for fabrication of the micro-heater and his contributions to nanoprinting, and to Dimos Poulikakos for introducing us to this technology. We thank Burak Gurlek, Stephan Götzinger and Dimos Poulikakos for discussions and helpful comments on the manuscript, and Tobias Utikal, Fabian Greiner, and Maksim Schwab for instrumentation and technical support.

\subsubsection*{Funding}
This research was supported by the Max Planck Society.
\subsubsection*{Author contributions}
M.M. developed the printing recipe, fabricated the sample, performed experiments and analyzed the data. V.S. and A.S. wrote the paper and supervised the project.
\subsubsection*{Competing interests}
There are no competing interests to declare.
\subsubsection*{Data, code and materials availability}
All data needed to evaluate the conclusions in the paper are present in the main text and will be publicly available upon peer-review.
\renewcommand{\refname}{References}
\bibliography{main}
\bibliographystyle{sciencemagall}

\clearpage

\end{document}